\documentclass[twocolumn]{aastex7}

\usepackage{CJK}
\usepackage{enumitem}

\begin{document}
\begin{CJK*}{UTF8}{gbsn}
\title{Planet-Planet Scattering Can Explain Gaia's Eccentric, Near-Coplanar Giant Planet Pairs}
\newcommand{\memotl}[1]{ \textcolor{magenta}{$TL[$ \bf{#1} $]$}}

\defcitealias{lammers2026gaiadr4revealscoplanarity}{L26}
\newcommand{\cta}{\citetalias}
\newcommand{\cpa}{\citepalias}

\shortauthors{Lu et al.}

\correspondingauthor{Tiger Lu}
\email{tlu@flatironinstitute.org}

\author[0000-0003-0834-8645]{Tiger Lu (陆均)}
\altaffiliation{Flatiron Research Fellow}
\affiliation{Center for Computational Astrophysics, Flatiron Institute, 162 Fifth Ave, New York, NY 10010, USA}
\email{tlu@flatironinstitute.org}  

\author[0000-0001-9985-0643]{Caleb Lammers}
\affiliation{Department of Astrophysical Sciences, Princeton University, 4 Ivy Lane, Princeton, NJ 08540, USA}
\email{caleb.lammers@princeton.edu}  

\author[0000-0002-4265-047X]{Joshua N. Winn}
\affiliation{Department of Astrophysical Sciences, Princeton University, 4 Ivy Lane, Princeton, NJ 08540, USA}
\email{jnwinn@princeton.edu}

\author[0000-0001-5032-1396]{Philip J. Armitage}
\affiliation{Center for Computational Astrophysics, Flatiron Institute, 162 Fifth Ave, New York, NY 10010, USA}
\affiliation{Department of Physics and Astronomy, Stony Brook University, Stony Brook, NY 11794, USA}
\email{parmitage@flatironinstitute.org}

\author[0000-0001-9480-8526]{Juan I. Espinoza-Retamal}
\altaffiliation{51 Pegasi b Fellow}
\affiliation{Department of Astrophysical Sciences, Princeton University, 4 Ivy Lane, Princeton, NJ 08540, USA}
\email{jiespinozar@princeton.edu}

\begin{abstract}
Gaia DR4 astrometry and archival radial velocity data have revealed that pairs of giant planets often have eccentric orbits, yet their orbital planes tend to be well aligned. Generic scattering models predict larger mutual inclinations than those observed---can planet-planet scattering account for this combination of high eccentricity and low mutual inclination? We ran ${\sim}10^5$ N-body simulations of initially compact three-planet systems, with simulations tailored to each of the observed host stars. We applied an observational selection function appropriate to each star, to allow a direct comparison between the simulated and observed populations. We find that the observed distributions of mutual inclination and eccentricity are consistent with a dominant role for planet-planet scattering once selection effects are accounted for. The apparent tension with the data arose because planets launched onto highly inclined orbits also tend to have long orbital periods, beyond the reach of existing surveys. Simulations with highly unequal initial planet masses struggled to reproduce the observed planet separations and mass ratios. A small number of systems cannot easily be reproduced in our simulations: very compact eccentric pairs, which could result from convergent disk-driven migration, and pairs in which the inner planet is both more massive and more eccentric than its outer companion. The origins of the latter systems remain puzzling. Our simulations predict a large, unseen population of giant planets on long-period ($\gtrsim$30 year), eccentric, and inclined orbits.

\end{abstract}

\section{Introduction}
The orbital architectures of planetary systems---the masses of the planets and the spacings, eccentricities, and orientations of their orbits---encode the history of their formation and dynamical evolution. For the compact systems of close-in, small planets discovered by \textit{Kepler} \citep{borucki_2010}, several architectural trends have emerged. Planets in the same system tend to have similar sizes and regular orbital spacings, the ``peas-in-a-pod'' pattern \citep{millholland2017kepler, weiss2018cks}. Their orbits also tend to be nearly coplanar \citep{lissauer_2011, fabrycky_2014}, with spacings that are often close to
the boundary of long-term stability \citep{Pu15}. 

Less is known about the architectures of systems of wider-orbiting giant planets, the exoplanetary analogs of Jupiter and Saturn. Our knowledge of these planets
comes primarily from long-term radial velocity (RV) surveys \citep[e.g.,][]{cumming2008keck, wittenmyer2020cool, rosenthal2021cls}. An important early finding of these surveys was the prevalence of large eccentricities \citep{marcy2005observed, butler2006catalog}, a finding that has been interpreted as evidence for earlier dynamical activity, especially planet-planet scattering \citep[e.g.,][]{rasio1996dynamical, weidenschilling1996scattering, lin1997origin}. RV surveys have since constrained the occurrence and multiplicity of giant
planets \citep{wright2009ten, fulton2021cls}. However, with rare exceptions \citep[e.g.,][]{laughlin2001short}, RV data alone provide only minimum masses ($m \sin i$) and do not constrain mutual inclinations $i_\mathrm{mut}$---the angles between orbital planes. Until recently, mutual inclinations had been measured for only a handful of multi-giant systems \citep[e.g., ][]{mcarthur2010new, mills2018kepler, bgagliuffi2025jwst} and for a few cold giants with inner small planets \citep{2020MNRAS_hatp11bc_obliquity, derosa2020significant, an2025significant}. Whether these individual systems
are representative of the broader population had been unclear.

The fourth data release (DR4) of the \textit{Gaia} mission \citep{gaia2026dr4}
has brought new insights. 
With joint fits of \textit{Gaia}'s time-series astrometry and archival
RV data, \citet[][hereafter L26]{lammers2026gaiadr4revealscoplanarity}, \cite{handley2026clsgaiaiimutualinclinations}, and \citet{kalinowski2026coplanar} constrained the mutual inclinations of giant planet pairs in approximately 40 systems.
The common finding of these studies is that giant-planet pairs 
tend to have well-aligned orbital planes ($i_\mathrm{mut}\lesssim 15^\circ$) despite often
having large eccentricities. This seems to pose a challenge to the planet-planet scattering hypothesis, which predicted broad distributions of both eccentricities and mutual inclinations
\citep[e.g.,][]{juric_tremaine_2008, chatterjee_2008}.

In this work, we show that once observational selection effects are taken into account, planet--planet scattering reproduces the observed combination of eccentricity excitation and near-coplanarity at the population level. Some of the largest mutual inclinations produced by planet-planet scattering occur in systems in which the outer planet was launched onto a distant orbit, beyond the reach of DR4 astrometry and existing RV baselines. A fair comparison with the observations therefore requires applying the same selection criteria to simulated systems. 

The outcomes of dynamical instabilities depend strongly on the mass ratios of the planets \citep{ford2008, raymond2010disks, petrovich2015chem}. In a close encounter between unequal-mass planets, the more massive planet experiences a smaller
change in velocity \citep{Pu_Lai_2021}, and a giant planet can eject a much less massive companion without significant alteration of its own orbit
\citep{fernandez1984some}. The surviving pairs therefore carry information
about the initial masses; we show that systems with strongly unequal initial masses have great difficulty reproducing the observed mass ratios and separations. Our simulations also predict that many apparently single giant planets have distant, eccentric, and moderately inclined companions, whose occurrence and masses depend on the initial mass ratios and so offer a further test.

\section{Simulations}

\subsection{Setup}
We ran 102,000 \textit{N}-body simulations with the default settings of the \texttt{TRACE} integrator \citep{Lu_TRACE}, as implemented in \texttt{REBOUND} \citep{Rein_2012}. To allow for a fair comparison to the observations, we tailored simulations to each of the 34 stars in the \cta{lammers2026gaiadr4revealscoplanarity} sample,
running 3{,}000 simulations per star with the initial conditions described below. This let us match each star's mass $M_*$ and later apply the appropriate observational selection function described in \S \ref{sec:selection}.

In two-planet scattering simulations, one planet is usually lost \citep[e.g.,][]{ford2008, lu202614her}. Thus, we initialized systems with three giant planets on nearly circular and coplanar orbits, the simplest configuration that commonly leaves two survivors.
We labeled the planets 1, 2, and 3 in order of increasing initial semimajor axis,
and adopted the stellar masses of the \cta{lammers2026gaiadr4revealscoplanarity} sample
(ranging from $0.12$--$2.7 \: M_\odot$). The total mass of the three planets was drawn log-uniformly
from the range (2--30)$M_\mathrm{J} \times (M_*/M_\odot)$.
By scaling the total planetary mass with the stellar mass, we ensured that each set of simulations associated with a given host had the same distribution of planet-to-star mass ratios. The individual masses were drawn by choosing two points uniformly at random on
the interval $[0, 1]$: the three segments they defined gave the fractions of the total mass assigned to each planet. We required each planet to have at least 1/15th of the total mass. Planets were assigned to the three orbits in random order. 

Following \citet{gilbert2020information}, we quantified how unequally mass was shared among the planets of a system by the mass partitioning parameter $\mathcal{Q}$, defined as
\begin{equation}
    \mathcal{Q} \equiv \frac{N_\mathrm{p}}{N_\mathrm{p}-1} \sum_{i=1}^{N_\mathrm{p}} \left( \frac{m_i}{\Sigma_{j} m_j} - \frac{1}{N_\mathrm{p}} \right)^{2},
    \label{eq:Q}
\end{equation}
where both sums run over the number of planets, $N_\mathrm{p}$. For equal-mass planets,
$\mathcal{Q} = 0$. Given our adopted minimum planet
mass, the maximum value of $\mathcal{Q}$ in
our simulations is 0.64. For reference, the four giant planets in the outer Solar System have $\mathcal{Q} = 0.41$. Because our sampling procedure
favored low values of $\mathcal{Q}$, we used rejection
sampling to obtain 500 systems per host star
in each of six bins of $\mathcal{Q}$, of width $0.1$ except for the last bin, which spanned $0.50$--$0.64$.

The innermost planet was initialized at $a_1 = 3\,\mathrm{AU} \times(M_*/M_\odot)$, which ranged from $0.37$ to $8.1$\,AU across the sample. This was meant to represent the location of the water-ice line, which is inferred to have been located at approximately 3~AU from Solar System data \citep{hayashi1981structure}, and is where giant planet occurrence is expected to peak \citep{ida2004deterministic, fulton2021cls}.  The linear scaling
of $a_1$ with stellar mass was chosen because the location of the ice line (for a disk heated by stellar irradiation) roughly scales with $L_*^{1/2}$ \citep{hayashi1981structure}, and young star luminosity scales with $M_*^2$ \citep{andrews2013mass}. The planets' initial semimajor axes 
were chosen such that $a_{i+1} - a_i = 3 \:R_{\mathrm{H},i}$\footnote{We chose a relatively compact configuration to induce instabilities quickly. The initial separation between planets is not expected to impact the dynamical outcomes of scattering \citep{juric_tremaine_2008, Pu_Lai_2021}. It only changes the time to instability; $\log t_\mathrm{instab}$ grows roughly linearly with separation in units of $R_\mathrm{H}$ \citep{marzari_2002}. We have verified with a smaller sample of simulations, initially spaced at $4$, $5$ and $6$ mutual Hill radii, that our results are not sensitive to initial separations.},
where $R_{\mathrm{H},i}$ is the mutual Hill radius, as defined in \cite{Chambers_1996},

\begin{equation}
    \label{eq:mhr}
    R_{\mathrm{H},i} = \frac{a_{i+1} + a_{i}}{2} \left(\frac{m_{i+1} + m_{i}}{3 M_*}\right)^{1/3}.
\end{equation}
Initial eccentricities were drawn from a Rayleigh distribution with scale $0.05$, inclinations uniformly between $0^\circ$ and $2^\circ$, and the remaining orbital angles uniformly between $0$ and $2\pi$. Because the planet masses and initial semimajor axes both scale with $M_*$, dimensionless quantities such as mass ratios, period ratios, and mutual Hill spacings share the same distribution regardless of stellar mass.
The physical scales of the planets and their orbits do affect the relative importance of collisions and ejections, as well as the observability of the survivors. Ejections dominated in all our simulations
(\S\ref{sec:results}), and we account for observability in \S\ref{sec:selection}.

Each simulation was integrated for $10^6$ initial orbital periods of the innermost planet (spanning $0.6$--$14$ Myr across our sample), with a timestep equal to $1/50$th of that period. Collisions between planets were declared when their separations became smaller than the sum of their physical radii, and were
treated as perfectly inelastic mergers. We assigned radii with the mass--radius relation of \citet{chen2017radius}: $R_i = R_\mathrm{J} \left(m_i/0.414\,M_\mathrm{J}\right)^{0.589}$ for $m_i$ below $0.414 \,M_\mathrm{J}$ and $R_i = 1\,R_\mathrm{J}$ above it. Planets
passing within $0.008$ AU, the approximate tidal disruption radius for a giant planet \citep{matsumura2010tidal}, were removed.
We also removed planets when they became unbound and
reached separations larger than $10^3$ AU from the center of mass.

\subsection{Results}
\label{sec:results}

\begin{figure}
    \centering
    \includegraphics{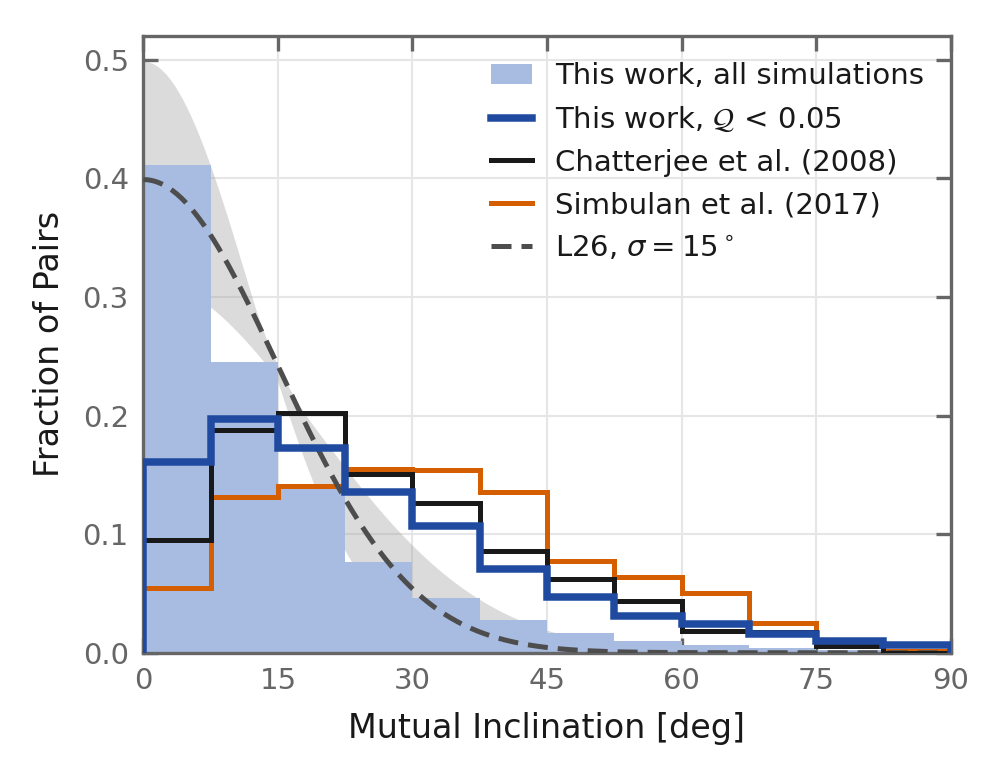}
    \caption{The mutual inclination distribution of our simulations that retained two bound giant planets (solid light blue). For reference we also plot those of \cite{chatterjee_2008} and \cite{simbulan2017connecting} in black and orange, respectively, as well as the subset of our simulations with initial mass partitioning
    $\mathcal{Q} < 0.05$ (dark blue). The observational constraints of \cta{lammers2026gaiadr4revealscoplanarity} are shown in gray. All distributions have a broader tail of highly mutually inclined systems, in apparent tension with observations. Systems with $i_\mathrm{mut} > 90^\circ$, which make up $1.5\%$ of our simulations, are not shown.}
    \label{fig:chatterjee}
\end{figure}
Most of our simulations (61.8\%) resulted in two surviving giant planets,
with the third planet having been lost to ejection (85.6\%), a collision
with another planet (11.1\%) or tidal disruption by the star (3.4\%).
The remaining simulations left either one surviving
planet (37.7\%) or all three planets (0.5\%). For systems with two surviving planets, we plot our mutual inclination distribution, along with those of \cite{chatterjee_2008} and \cite{simbulan2017connecting} for reference, in Figure \ref{fig:chatterjee}. For a closer comparison with the simulations of \cite{chatterjee_2008}, we also plot the subset of our simulations with $\mathcal{Q} < 0.05$, which is more representative of their initial conditions (whose masses span only $0.4$--$1.2\: M_\mathrm{J}$). Our $\mathcal{Q} < 0.05$ results were qualitatively consistent with those of \cite{chatterjee_2008} and \cite{simbulan2017connecting}, with some differences that may be attributable to differences in initial conditions: for instance, \citet{chatterjee_2008} used initial inclinations of up to $10^\circ$, while \cite{simbulan2017connecting} ran simulations of $4-5$ planets initialized at $10$ AU.

None of these distributions provided a good match to the mutual inclinations measured by \cta{lammers2026gaiadr4revealscoplanarity}. Of the
distributions plotted in Figure \ref{fig:chatterjee}, the
best match to the observations is from our full set of simulations; even in that case, the simulations
predict too many large misalignments. A half-Gaussian fitted to the simulated distribution has a best-fit $\sigma=27^\circ$. This result is partially driven by the 1.5\% of simulations that end with retrograde orbits that are not plotted; excluding those cases gives $\sigma = 20^\circ$.
In contrast, \cta{lammers2026gaiadr4revealscoplanarity}
reported $15_{-3}^{+4}{}^\circ$ with the same half-Gaussian fit to the data.

\begin{figure}
    \centering
    \includegraphics{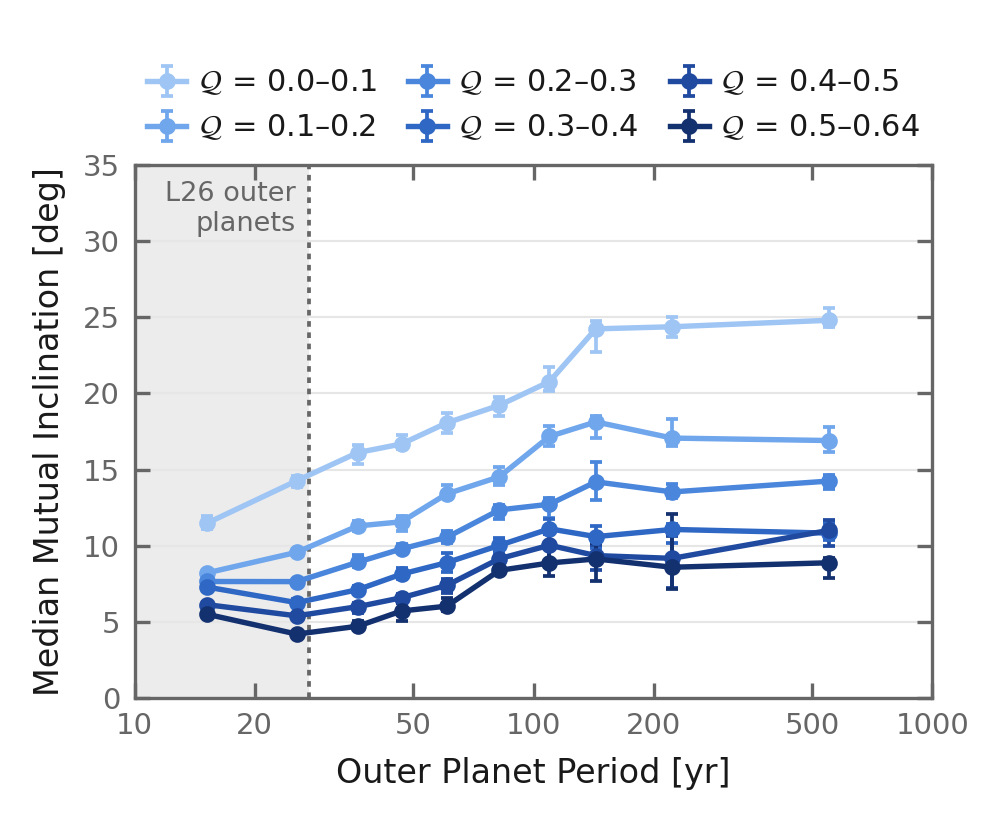}
    \caption{Median mutual inclinations (per period bin) of simulations with two surviving giants, as a function of the outer planet's period, for each $\mathcal{Q}$ ensemble. Error bars indicate the 68\% bootstrap confidence intervals for the medians. The extent of the \cta{lammers2026gaiadr4revealscoplanarity} population is shaded in gray.}
    \label{fig:aout_sigma}
\end{figure}

Figure \ref{fig:aout_sigma} plots the mutual inclination distribution of the simulations with two surviving giants, as a function of the outer planet's orbital period, separately
for each $\mathcal{Q}$ ensemble. In each period bin, we plot the median mutual inclination. For the ensemble with the most nearly equal initial masses
($\mathcal{Q} < 0.1$), the final mutual inclination
distribution became broader with increasing
outer-planet period, particularly beyond
the range of periods probed by \cta{lammers2026gaiadr4revealscoplanarity} (approximately 30 years). With increasingly unequal initial masses (higher $\mathcal{Q}$), both the mutual inclinations and their dependence on the outer planet's period diminished. Within the range probed by \cta{lammers2026gaiadr4revealscoplanarity}, the median mutual inclinations of all ensembles lie between $4^\circ$ and $15^\circ$; the ensembles diverged mainly at longer periods.

In two-planet systems, the inclinations and eccentricities undergo secular oscillations,
and the final snapshot of each simulation
captured only one phase of these oscillations.
We checked whether our ensemble results were sensitive
to the choice of snapshot by repeating our analysis with time-averaged orbital elements (over many secular cycles) and with snapshots at randomly chosen times. Neither choice significantly impacted our results. For simplicity, we therefore reported the orbital elements from the final snapshot of each simulation.

\section{Population-Level Analysis}
\subsection{Selection Function}
\label{sec:selection}
In our simulations, the largest mutual inclinations involved distant outer companions ($P > 30$ years), whose orbits would be poorly constrained by Gaia DR4 astrometry and existing RV observations. Below, we pursue a fairer comparison with the data by restricting our analysis to simulated systems in which the mutual inclination would have been measurable.

The selection function of \cta{lammers2026gaiadr4revealscoplanarity} was modeled using the following procedure. For each surviving planet pair,\footnote{For the $511 \:({<}1\%)$ of systems which retain three planets, we performed this analysis for all three pairs. If multiple pairs passed our selection criteria, we selected the one with the lowest $\sigma_{i_\mathrm{mut}}$.} we computed the angular semimajor axis $\alpha$ of the stellar reflex motion due to each
planet, and estimated the single-measurement astrometric uncertainty $\sigma_\mathrm{fov}$, using Equations~1 and 9 of \cite{LammersWinn_GaiaForecast}. This involved treating each simulated star as though it were one of the $34$ observed stars, with distances and G-band magnitudes from the NASA Exoplanet Archive \citep{christiansen2025exoplanet}. We estimated the uncertainty in the mutual inclination, $\sigma_{i_\mathrm{mut}}$, using Equation~1 of \cta{lammers2026gaiadr4revealscoplanarity}. 
As in \cta{lammers2026gaiadr4revealscoplanarity}, we retained systems for which $\sigma_{i_\mathrm{mut}} < 40^\circ$ and
for which both orbital periods are shorter than the RV time baseline for the host star. 
Of the 63,445 simulations with at least two surviving planets, 22,175 ($35\%$) satisfied these criteria. 

\begin{figure*}
    \centering
    \includegraphics{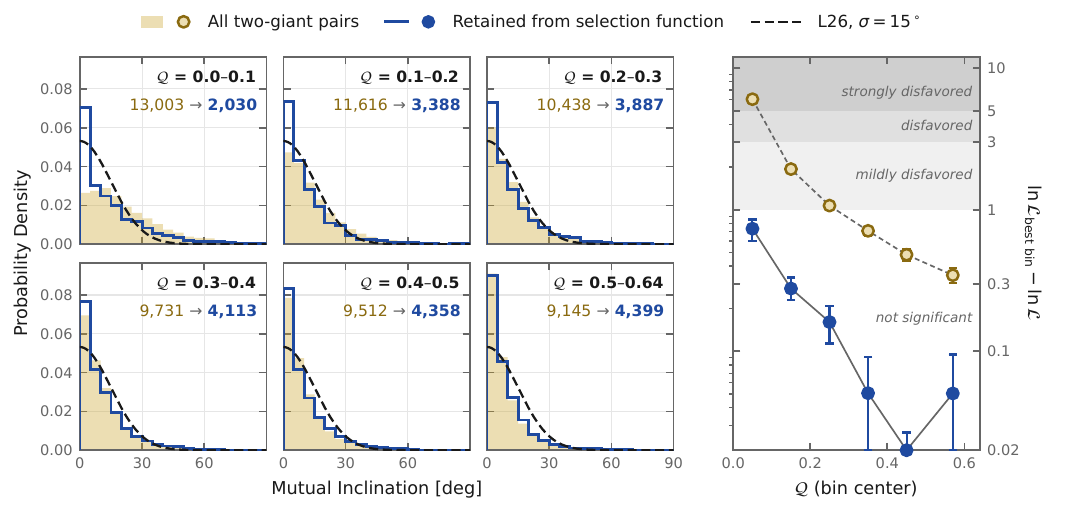}
    \caption{\textit{Left:} Mutual inclination distributions of the simulated planet pairs, grouped by $\mathcal{Q}$. All simulation results are plotted in solid gold, with those that pass the selection cut in blue. The best half-Gaussian fit to the data reported by \cta{lammers2026gaiadr4revealscoplanarity} is overplotted. In each cell, we report the total number of simulations in the ensemble, and the number that passed our selection cut. \textit{Right:} Relative likelihoods
    of the mutual inclination distributions predicted
    by the six ensembles, given the  \cta{lammers2026gaiadr4revealscoplanarity} data. Error bars indicate the 68\% bootstrap intervals for the medians. The $\mathcal{Q} = 0.4$--$0.5$ bin post-selection cut is favored, but not significantly. The evidence categories of \cite{KassRaftery1995} are shaded in gray.}
    \label{fig:imut_evidence}
\end{figure*}
The fraction of systems surviving the selection criteria depended strongly on $\mathcal{Q}$. Only 16\% of the $\mathcal{Q} < 0.1$ ensemble passed the selection criteria,
which removed much of the high-inclination tail of the distribution.
In contrast, 48\% of the $\mathcal{Q} = 0.5$--$0.64$ ensemble passed the selection criteria, which left the
shape of the distribution nearly unchanged (Figure~\ref{fig:imut_evidence}, left panels). The selection
criteria removed many of the distant companions: 77\% of planets with $P < 20$ years were retained, while only 5\% with $P > 20$ years were retained. Finally, less massive outer companions were also preferentially removed: systems that passed the selection cut had a median mass ratio of $m_\mathrm{out}/m_\mathrm{in} \approx 3.1$, compared to $m_\mathrm{out}/m_\mathrm{in} \approx 0.43$ for pairs that were removed.

\subsection{Comparison to Mutual Inclinations}
We compared the simulated mutual inclination distributions with the observational constraints of \cta{lammers2026gaiadr4revealscoplanarity}. A direct comparison with the posterior medians would have been misleading: 19 of the 34 systems in their sample have mutual inclination uncertainties larger than $10^\circ$, resulting in broad posteriors centered on $90^\circ$ due to the uniform $i_\mathrm{mut}$ prior. In these cases, the posterior
medians likely do not represent their true mutual inclinations. Instead, we evaluated how well each of our $\mathcal{Q}$ ensembles explains all 34 posteriors jointly, using the hierarchical likelihood of \cta{lammers2026gaiadr4revealscoplanarity} (their Equation~2), with $f(i_\mathrm{mut})$ set to the simulated distribution in each $\mathcal{Q}$ bin. Figure~\ref{fig:imut_evidence} shows the comparison for all simulated two-giant pairs and for only those that pass the selection function criteria.

Without the selection criteria, the data disfavored the $\mathcal{Q} < 0.1$ ensemble relative to those with more unequal initial
masses. After filtering the simulations with the observational selection criteria,
the $\mathcal{Q} < 0.1$ ensemble is still disfavored
in a relative sense, but not by enough to be
statistically compelling.
Applying the selection cut raises the likelihood for each ensemble, by up to two orders of magnitude for the low-$\mathcal{Q}$ ensembles, because it preferentially
removes systems with outer periods exceeding 30 years,
for which the ensembles differ most. Because these likelihoods are relative, we also tested the absolute goodness of fit: all six ensembles passed a two-sample KS test ($p = 0.11$--$0.92$). Therefore, the observed
mutual inclination distribution is consistent with our planet--planet scattering simulations, but is insufficient to constrain $\mathcal{Q}$ on its own. To obtain such constraints, we turned to other orbital properties.

\subsection{Comparison to Eccentricities, Separations and Mass Ratios}
\begin{figure*}
    \centering
    \includegraphics{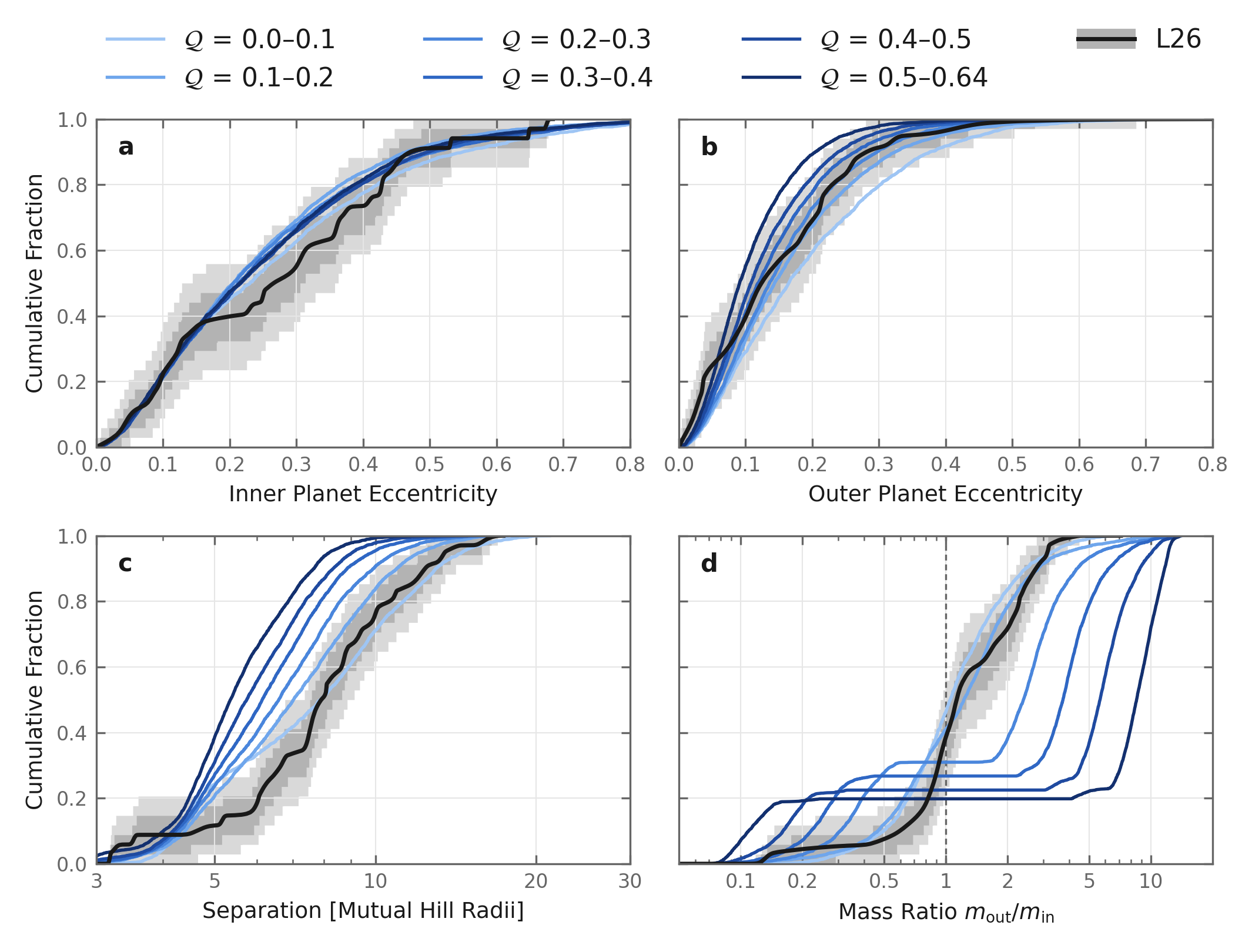}
    \caption{Cumulative distributions of \textbf{(a)} inner planet eccentricity, \textbf{(b)} outer planet eccentricity, \textbf{(c)} separation in mutual Hill radii and \textbf{(d)} mass ratio $m_\mathrm{out}/m_\mathrm{in}$ for our systems with two surviving giants that pass our selection cut. Different shades of blue denote each $\mathcal{Q}$ ensemble. In black, we show the cumulative posterior distributions
    for the \cta{lammers2026gaiadr4revealscoplanarity}
    sample, with 68\% and 95\% confidence intervals (dark and light gray, respectively) derived from resampling the posteriors 4000 times with replacement.}
    \label{fig:other}
\end{figure*}

Figure~\ref{fig:other} compares the distributions
of orbital eccentricities, separations,
and mass ratios of the simulated planet pairs retained by our selection function
with those of the \cta{lammers2026gaiadr4revealscoplanarity} sample. These quantities are well-constrained observationally, so the simulation outputs can be compared directly with the posterior medians.
Error bars represent 68\% and 95\% intervals from resampling the \cta{lammers2026gaiadr4revealscoplanarity} observational posteriors.

\begin{itemize}
    \item \textbf{Eccentricities}. The distributions
    of eccentricities of both the inner and outer planets (panels a and b) were broadly consistent with the observations
    for all six $\mathcal{Q}$ ensembles. Two-sample KS tests
    returned $p>0.28$ for $e_\mathrm{in}$ and $p>0.08$ for $e_\mathrm{out}$, regardless of which $\mathcal{Q}$ ensemble
    was chosen for the comparison. All six ensembles
    also reproduced the observed tendency for inner planets to
    have more eccentric orbits than their outer
    companions. Thus, the eccentricity distributions alone
    do not help to distinguish the different initial
    mass hierarchies.

    \item \textbf{Orbital separations.} 
    We expressed the separation between surviving
    planets in units of their mutual Hill radius (Equation~\ref{eq:mhr}). The ensembles with large $\mathcal{Q}$ tended to generate more compact systems than are observed. A two-sample KS test gave $p < 0.05$ for all ensembles with $\mathcal{Q} \geq 0.2$.

    \item \textbf{Mass ratios.} The observed mass ratios
    also favored the low-$\mathcal{Q}$ ensembles. A two-sample
    KS test gave $p < 0.05$ for all ensembles with $\mathcal{Q} \geq 0.2$. 

    Part of this preference arises from the definition of $\mathcal{Q}$ itself, rather than from the dynamics, because the allowed range of $\mathcal{Q}$ depends
    on our choice of minimum planet mass. In the \cta{lammers2026gaiadr4revealscoplanarity} sample, the inner and outer planets tended to have comparable masses, with a median mass ratio of $m_\mathrm{out}/m_\mathrm{in} = 1.12$. Suppose two planets of equal mass eject a less-massive companion with a fraction $f_\mathrm{ej}$ of the total mass. Equation~\ref{eq:Q} then reduces to $\mathcal{Q} = (1- 3f_\mathrm{ej})^2/4$, which is maximized as the ejection mass approaches zero. Our minimum mass $f_\mathrm{ej} \geq 0.067$ enforces $\mathcal{Q}_\mathrm{max} = 0.16$ in this scenario, so a smaller minimum mass would raise the upper edge of our favored range. In practice, the effect is probably modest. Reproducing the observed eccentricities likely requires a substantial ejected mass \citep{Pu_Lai_2021}, making values of $\mathcal{Q}$ near this upper limit unlikely.
\end{itemize}
Taken together, the observed architectures favor $\mathcal{Q} \leq 0.2$. Once selection effects are modeled, the mutual inclinations and eccentricities are consistent with every ensemble, while the orbital separations and mass ratios of the surviving planets disfavor $\mathcal{Q} \geq 0.2$. The ensembles with $\mathcal{Q} < 0.1$ and $\mathcal{Q} = 0.1$--$0.2$ match the data comparably well.

\begin{figure*}
    \centering
    \includegraphics{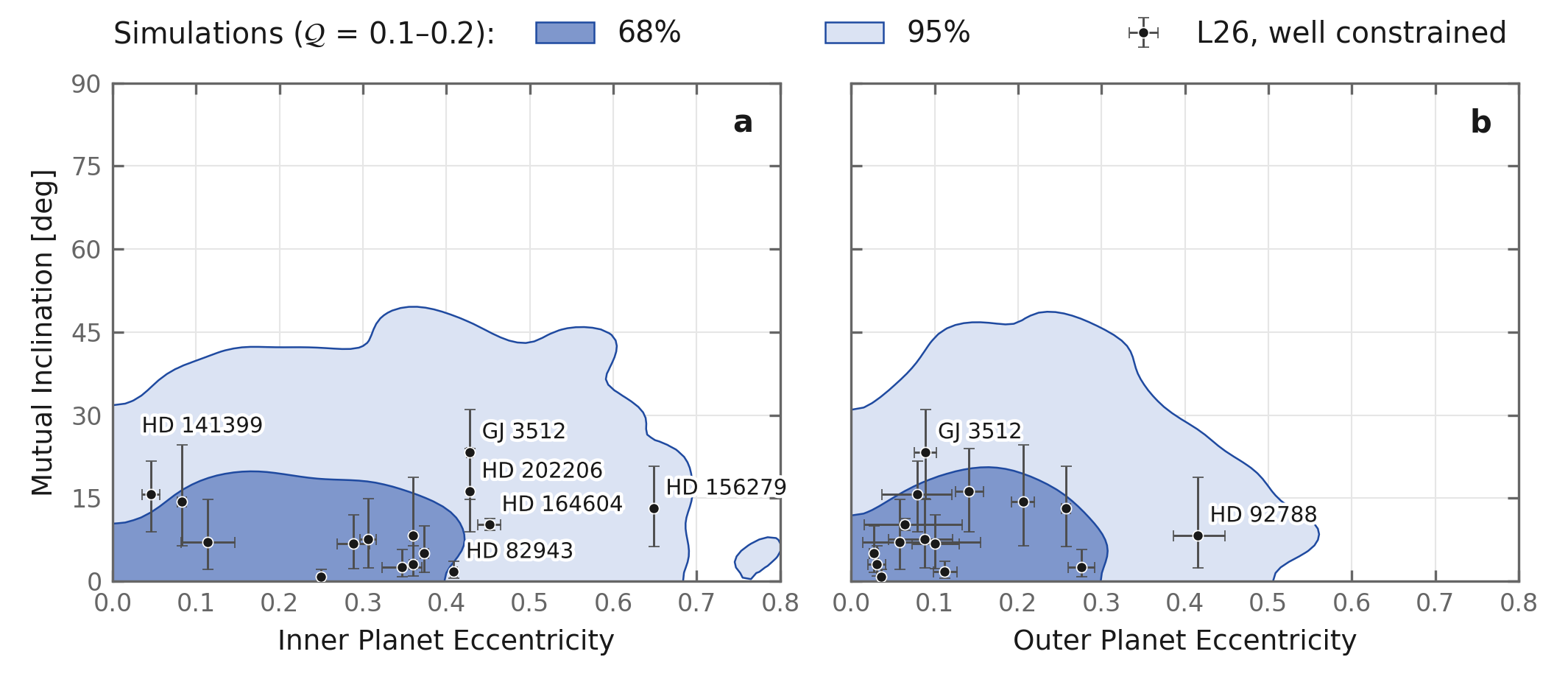}
    \caption{Joint distributions of mutual inclination and eccentricity for the inner \textbf{(a)} and outer \textbf{(b)} planets. Blue contours represent our $\mathcal{Q}=0.1$--$0.2$ ensemble, and black points correspond to the 15 well-constrained systems $(\sigma_{i_\mathrm{mut}} < 10^\circ)$ in the \cta{lammers2026gaiadr4revealscoplanarity} sample. Error bars are 68\% confidence intervals.}
    \label{fig:joint}
\end{figure*}

Because the coexistence of large eccentricities and small mutual inclinations is the most surprising aspect of the observed population, Figure~\ref{fig:joint} compares them jointly for the $\mathcal{Q} = 0.1$--0.2 ensemble, using only the simulated pairs that pass our selection criteria. Our simulations routinely combine inner-planet eccentricities of 0.3--0.5 with mutual inclinations below $15^\circ$. Every well-constrained system in the L26 sample lies within the 95\% contour of the simulations, and most lie within the 68\% contour. The other $\mathcal{Q}$ ensembles look similar.

\subsection{A Preliminary Test at Longer Periods}
Figure~\ref{fig:aout_sigma} suggests that the most misaligned planet pairs might have outer planets with orbital periods beyond the present-day reach of \textit{Gaia} DR4 and RV surveys. \cite{kalinowski2026coplanar} recently combined
\textit{Gaia} and \textit{Hipparcos} \citep{perryman1997hipparcos} astrometry to constrain mutual inclinations for systems with outer planet periods of up to 110~years.
Splitting their sample at an outer planet period of 14 years, they inferred Fisher-distribution widths of $10.0^{+2.0}_{-1.7}{}^\circ$ and $9.3^{+2.7}_{-2.1}{}^\circ$ for the shorter- and longer-period subsets, respectively. We examined the change in width across the same period
boundary in our simulations. Fitting the same Fisher distribution to our simulated pairs, we found that the width grew by $3.5^\circ$ for $\mathcal{Q} < 0.1$, by $1.8^\circ$ for $\mathcal{Q} = 0.1$--0.2, and shrank by 0.9--$2.5^\circ$ for $\mathcal{Q} \geq 0.2$. The lack of a significant rise across the split measured by \cite{kalinowski2026coplanar} tentatively hints at a larger $\mathcal{Q}$, but the current data are not sufficiently precise to distinguish between the ensembles. This comparison is also qualitative, since we did not model the selection criteria of the sample analyzed by \cite{kalinowski2026coplanar}. Longer astrometric baselines from \textit{Gaia} DR5 might provide more insight.

\section{Individual Systems}
\label{sec:individual_systems}
Which observed systems were easily reproduced by
our simulations, and which were the most challenging? 
To explore this question, we searched our simulation
ensemble for analogs of each of the 15 well-constrained systems $(\sigma_{i_\mathrm{mut}} < 10^\circ)$ in the 
\cta{lammers2026gaiadr4revealscoplanarity} sample. 

To quantify how readily scattering can reproduce
the key properties of real systems, we represented
each observed system as a point in a five-dimensional parameter space with coordinates $m_\mathrm{out}/m_\mathrm{in}$, $\Delta$ (the separation in mutual Hill radii), $e_\mathrm{in}$, $e_\mathrm{out}$, and $i_\mathrm{mut}$. We then populated the parameter space with points representing simulated systems. For each real system, we asked how often simulated systems occupy the same neighborhood of parameter space. For a given point, we defined its neighborhood as a box with dimensions of 
$\pm20\%$ in $m_\mathrm{out}/m_\mathrm{in}$, $\pm1$ in $\Delta$, $\pm0.1$ in each eccentricity, and $\pm10^\circ$ in $i_\mathrm{mut}$. The number of simulated points inside this box measures how densely scattering populates that region of parameter space. The chosen dimensions of the box are somewhat
arbitrary, but we confirmed that small changes
do not significantly affect our subsequent results.

To determine whether a given neighbor count
is unusually large or small, we performed the same
calculation for each simulated system. 
We defined the typicality statistic $T$ \citep[e.g.,][]{hyndman1996computing, raveri2021non}
as the percentile rank of the neighbor count
among the entire distribution of simulated systems.
For example, a real system with $T = 50\%$ has the median
number of neighbors, and a system with $T = 5\%$ lies in a more sparsely populated region of parameter space than 95\% of the simulated systems. To account for the observational
uncertainties, for each real system we recomputed $T$ based on 1{,}000 random draws from the system's posterior.
We recorded the median value of $T$ and the 68\% confidence interval.

\begin{figure}
    \centering
    \includegraphics{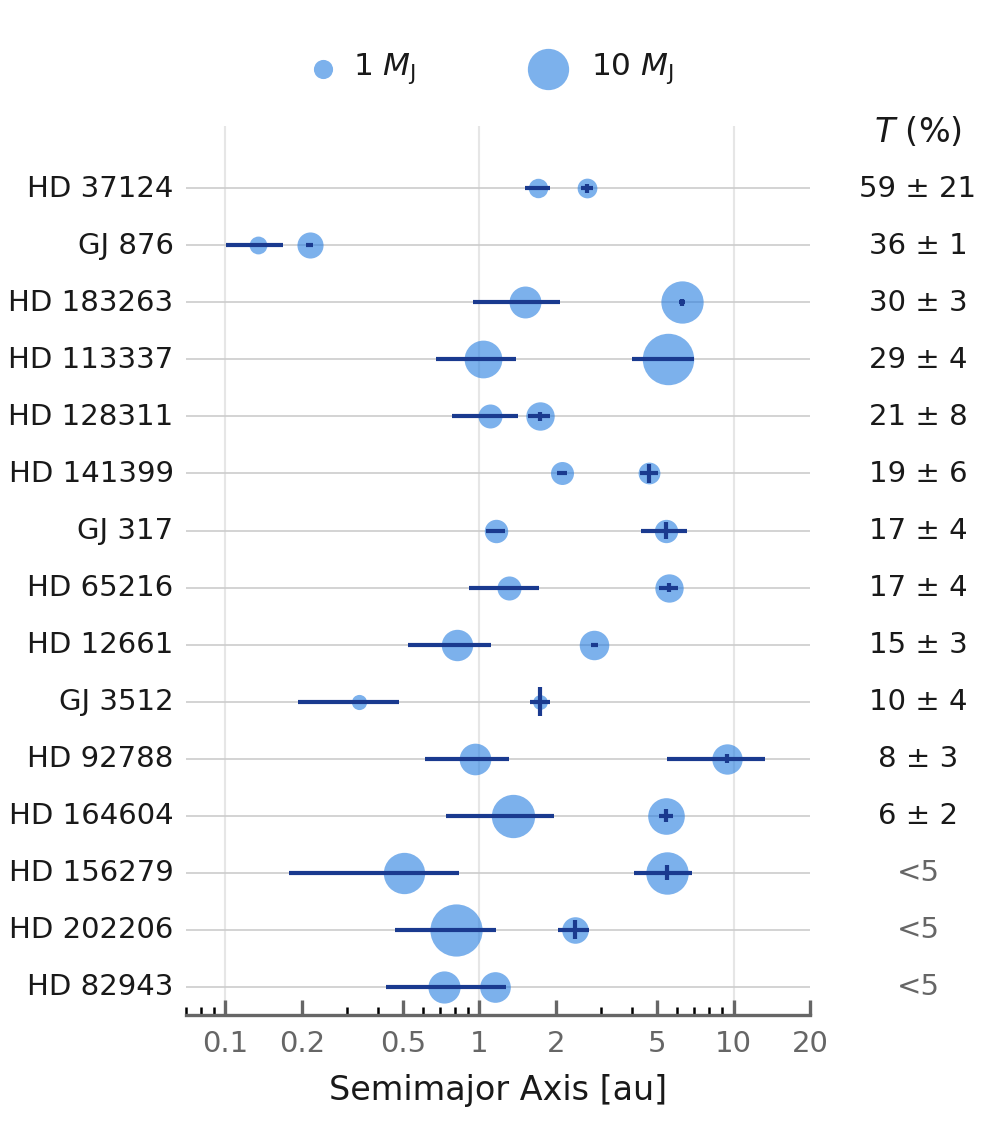}
    \caption{Orbital architectures of the 15 well-constrained giant-planet pairs $(\sigma_{i_\mathrm{mut}} < 10^\circ)$ in the \cta{lammers2026gaiadr4revealscoplanarity} sample. The symbol sizes convey the planet masses,
    the horizontal bars span the distance
    from periastron to apastron, and the vertical bars
    represent the mutual inclinations. Systems
    are ordered by the typicality statistic, $T$,
    printed at right.}
    \label{fig:grid}
\end{figure}
Figure~\ref{fig:grid} is a schematic of the
orbital architectures of the 15 well-constrained
systems in the \cta{lammers2026gaiadr4revealscoplanarity} sample.
The corresponding $T$ values are listed on the right.
Because the value of $T$ depends on our sampling of
initial conditions, it does not
quantify the probability that a given system
originated through scattering. Rather, our goal was to establish a relative ranking and thereby identify features of the observed architectures that were especially difficult to reproduce in the simulations.

A particularly difficult archetype to reconstruct was
a system in which the inner planet is both more massive
and has a much higher eccentricity than the outer
planet. For instance, HD~202206 hosts an eccentric brown dwarf $7.6 \times$ the mass of its outer companion ($e_\mathrm{in} = 0.43, e_\mathrm{out}=0.14$). HD~164604 also fits this archetype---the inner planet is $1.7\times$ the mass of the outer $(e_\mathrm{in}=0.45, e_\mathrm{out}=0.06)$. This is rarely seen in our simulations: among surviving pairs with a mass ratio of at least two, the heavier planet is the
more eccentric in only 17\% of cases, and eccentricity contrasts as large as those of HD~202206 and HD~164604 occur in less than 1\% of simulated pairs with similar mass ratios.

Four of the 15 systems lie within 5\% of a 2:1 period commensurability: HD~37124 \citep{wright2011california}, GJ~876 \citep{Marcy2001_gj876}, HD~128311 \citep{vogt2005five}, and HD~82943 \citep{mayor2004coralie}. As a result, they are compact, with separations that place them interior to their Hill stability limits \citep{Gladman93, barnes2006stability}. Compact systems are a common outcome of our simulations: ${\sim}66\%$ of our selected simulated pairs fall within 5\% of the Hill stability limit, an expected outcome of scattering \citep{raymond2009tight}. As such, three of the four systems are typical simulation outcomes. The exception, HD~82943, is hard to reproduce because the two planets are roughly the same mass, and the inner planet has $e=0.41$. In contrast, the eccentric planets in GJ~876 and HD~128311 are significantly less massive than their companions, while both planets in HD~37124 have low eccentricities ($e<0.11$). The significant eccentricity on a massive planet brings the system 10\% under its Hill stability limit, more compact than any of our simulated pairs.

Finally, HD~92788 and HD~156279 are widely-separated pairs with $P_\mathrm{out}/P_\mathrm{in} = 31$ and $36$, respectively. Scattering readily produces such wide separations: these systems are difficult to reproduce because the outer companions typically have periods longer than RV baselines; as such, the selection function retained less than 2\% of planets with $P_\mathrm{out}/P_\mathrm{in} > 25$. Recomputing $T$ without the selection cut for all systems, HD~92788 rose to $T = 43 \pm 3$ and became our fifth most typical system while HD~156279 had $T = 18 \pm 3$---its very eccentric inner planet ($e = 0.65$) remained somewhat difficult to reproduce. Unlike the dimensionless quantities compared in this section, the selection cut depended on our assumed initial semimajor axes. The inner planets of HD~92788 and HD~156279 orbit interior to 1 AU, whereas our innermost planets started at approximately 3~AU around these stars. In our simulations, scattering rarely moved a planet inward by more than about a factor of two: a pair with
$P_\mathrm{out}/P_\mathrm{in} > 25$ therefore typically has an outer period
$P > 50$ years, compared with 13 and 27 years for the observed outer
planets. These systems may indicate that some instabilities occurred closer to the
star than we assumed, perhaps among planets that experienced some inward migration before scattering.

\section{Discussion}

\subsection{Alternatives to Scattering}
Although scattering accounts
for many features of the observed population,
the results of \S\ref{sec:individual_systems}
suggest that other dynamical processes have
also been important. Two types of systems were rarely produced in our simulations: extremely compact eccentric pairs (e.g., HD~82943), and pairs in which the more
massive planet is interior and more eccentric (HD~202206 and
HD~164604).

Planet--disk interactions excite giant planet eccentricities primarily through resonance capture. Convergent migration readily captures giant planet pairs into resonance \citep{lee2002gj, kley2004evolution}, which can excite eccentricities comparable to those observed \citep{lee2004diversity}. In the absence of mean-motion resonances, however, it is difficult
for planet--disk interactions to excite large eccentricities of giant planets \citep{papaloizou2001eccentricity, duffell2015eccentric}. Because most of the eccentric pairs in the \cta{lammers2026gaiadr4revealscoplanarity} sample lie far from low-order mean-motion resonances, disk-driven evolution alone seems unlikely to account for the entire population, but it may explain the resonant systems. This case is strongest for HD~82943, whose compact, eccentric configuration is probably stable only because
of the resonance. Although our simulations reproduced the giant-planet pair in the GJ~876 system,
they did not account for the additional planets in the
system: GJ~876~b and c share a three-body Laplace resonance with the Neptune-mass planet GJ~876~e \citep{rivera2010lick, millholland2018new}. Scattering can plausibly generate resonant pairs \citep{raymond2008mmrs}, but the
formation of resonant chains is more
easily explained by convergent migration \citep{lee2002gj}. The case for resonance capture is weakest for HD~202206. It lies near the $5{:}1$ resonance, but \citet{Cao2026dynamical} argued that the inner brown dwarf's eccentricity would be difficult to raise during resonance capture.

Secular interactions with additional undetected companions may also be relevant, but it is unclear whether they can produce our most
challenging archetype: an eccentric inner planet more massive than its
outer companion. Secular forcing in nearly coplanar hierarchical systems can excite
the eccentricity of the inner planet without greatly increasing the mutual
inclination \citep[e.g.,][]{naoz2013, li_eccentricity_2014, petrovich_2015}. 
But such interactions require a source of
angular momentum deficit (AMD), such as an eccentric massive outer perturber.
The scarcity of analogs of
systems such as HD~164604 in our simulations,
which included secular interactions between
surviving planets, suggests that an additional
ingredient may be required. Traditional von Zeipel-Lidov-Kozai oscillations \citep{von_zeipel_1910, lidov1962evolution, kozai1962secular, naoz2016eccentric} driven by planet-planet interactions \citep[e.g.,][]{petrovich_warm} seem unlikely to be responsible for the eccentricities
of many of the giant planets in the
\cta{lammers2026gaiadr4revealscoplanarity} sample, given
the large mutual inclinations that are often
associated with this mechanism. Finally, secular chaos \citep{wu_2011, lithwick2014secular} tends to deliver AMD to the planet with the least orbital angular momentum, and
does not naturally lead to more massive, eccentric inner planets.

\subsection{Planet Formation Implications}
Among the simulations we conducted,
those with $\mathcal{Q} \leq 0.2$ --- for which the initial
planet mass ratios range from nearly unity
to moderately
unequal partitions such as 4:2:1 ---
provide the best overall match to the observations.
This degree of mass inequality
disfavors configurations dominated by a single planet, such as the present-day giant planets in the Solar System
($\mathcal{Q} = 0.41$ for all four giants
and 0.3 for Jupiter and Saturn alone), but is compatible with the near-equal masses of compact systems of small
planets ($\mathcal{Q} \approx 0.06$ for three-planet systems; \citealt{thomas2024tale}). 

Near-equal masses arise naturally for small planets if growth is limited by a local isolation mass that varies smoothly between neighboring planets, perhaps by the halting of pebble accretion \citep{lambrechts2014separating}. The final mass of a gas giant, by contrast, is set by runaway gas accretion, which depends on when runaway begins relative to disk dispersal and on how accretion is eventually halted \citep{tanigawa2007systemic, ginzburg2019runaway}. As a
result, existing models predict mass hierarchies ranging from near-equal \citep{xu2024earths} to a single dominant planet \citep{adams2020energy}. Our results disfavor the latter.
It would be interesting to know whether formation models for giant-planet formation could naturally
give rise to the low-to-moderate degree of mass inequality
favored by our simulations.

If dynamical instabilities are commonplace
among giant-planet systems, what brings the planets
sufficiently close together to provoke the instabilities?
It is possible that giant planets form in compact configurations \citep{thommes1999formation}. Alternatively, giant planets might form with larger separations, before convergent disk-driven migration brings them closer
together. While planet--disk interactions are expected to efficiently induce convergent migration \citep{lee2002gj}, they are also expected to park multi-planet systems in resonant chains that are resistant to instabilities \citep[e.g.,][]{morbidelli2007dynamics, tamayo2017convergent}. Giant planets may avoid resonant chains altogether: in the migration simulations of \citet{nagpal2024breaking}, systems of three or more giants frequently went unstable before capture into resonance, even with strong eccentricity damping. It is also possible that multi-giant systems are captured in stabilizing resonances that are later broken, analogous to the ``breaking the chains'' theory \citep{izidoro2017chains, dai2024prevalence} for smaller close-in planets. Proposed triggers include stochastic forcing from disk turbulence \citep{adams2008turbulence} or interactions with a residual planetesimal disk as invoked for the Solar System's giant-planet instability \citep{tsiganis2005}.

\subsection{Predictions for DR5, Direct Imaging and \textit{Roman}}

Many of our systems retain only one giant with an orbital period $P<30$ years, with a wide-orbiting companion beyond the reach of present-day surveys. Today, these systems would probably appear in the exoplanet catalog
as single-giant systems. Table \ref{tab:imaging} summarizes the properties of these companions. 
In our favored ensembles ($\mathcal{Q}\leq0.2$),
$48$--$63\%$ of the systems
with exactly one planet inside a 30-year orbit
had an additional companion within
a 1000-year orbit (100 AU around a Solar-mass star). These companions typically had
orbital periods of several decades and appreciable
eccentricities and mutual inclinations.
Some may be detectable through RV trends or
astrometric accelerations, while others
may be accessible to Gaia DR5 or
direct imaging with \textit{JWST} and the \textit{ELT}.
The prevalence of such companions among
apparently single-giant systems could provide
an additional test of the scattering scenario.
The occurrence rate and mass distribution of the distant
companions would also provide additional constraints
on the initial mass partitioning.

{\setlength{\tabcolsep}{3pt}   
\begin{deluxetable}{cccccc}
\tabletypesize{\small}
\tablecaption{Predicted wide companions of single giant planets with periods below 30\,yr \label{tab:imaging}}
\tablehead{\colhead{$\mathcal{Q}$} & \colhead{$f_{\rm c}$ (\%)} & \colhead{$P_{\rm c}$ (yr)} &
  \colhead{$m_{\rm c}/m_{\rm in}$} & \colhead{$e_{\rm c}$} & \colhead{$i_{\rm mut}$ ($^\circ$)}}
\startdata
0.0--0.1 & 63 & $89^{+198}_{-47}$ & $0.76^{+0.45}_{-0.27}$ & $0.49^{+0.28}_{-0.25}$ & $20^{+21}_{-12}$ \\
0.1--0.2 & 48 & $65^{+159}_{-29}$ & $0.48^{+0.66}_{-0.22}$ & $0.44^{+0.31}_{-0.24}$ & $14^{+17}_{-9}$ \\
0.2--0.3 & 36 & $58^{+125}_{-23}$ & $0.28^{+0.16}_{-0.11}$ & $0.41^{+0.29}_{-0.22}$ & $11^{+12}_{-7}$ \\
0.3--0.4 & 27 & $50^{+82}_{-16}$ & $0.19^{+0.09}_{-0.07}$ & $0.38^{+0.26}_{-0.20}$ & $9^{+10}_{-6}$ \\
0.4--0.5 & 21 & $47^{+61}_{-14}$ & $0.14^{+0.05}_{-0.04}$ & $0.35^{+0.24}_{-0.18}$ & $7^{+9}_{-5}$ \\
0.5--0.64 & 14 & $41^{+36}_{-9}$ & $0.10^{+0.03}_{-0.02}$ & $0.29^{+0.22}_{-0.16}$ & $6^{+8}_{-4}$ \\
\enddata
\tablecomments{Among simulations ending with exactly one giant planet with a period below 30\,yr, the percentage $f_{\rm c}$ with a
companion with a period of 30--1000\,yr, and that companion's orbital period, mass relative to the inner planet,
eccentricity, and mutual inclination with the inner planet. Values are medians with 16th--84th percentile ranges.}
\end{deluxetable}}

Another prediction of the scattering
scenario is a population of free-floating
giant planets.
In nearly all our simulations, at least
one planet was ejected. In the $\mathcal{Q} \leq 0.2$ ensembles, an average of 1.05 planets were
ejected per system. The lightest planet was usually the one that was ejected, with a typical
mass of about a quarter of that of the heaviest survivor. 
Given that about 20\% of FGK stars host giant planets within 20 AU \citep{fulton2021cls},
widespread planet--planet scattering could
give rise to a population of order
$0.2$ free-floating giants per star. 
This is comparable in 
magnitude to current estimates from
microlensing surveys \citep{mroz2017no, sumi2023microlensing}, although a quantitative
comparison would require accounting for the
mass distributions of the planets and their
host stars.
The Roman Galactic Bulge Time Domain Survey \citep{johnson2020predictions} should provide a more
reliable census of free-floating planets.

\section{Conclusions}
Motivated by recent measurements of the mutual
inclinations of giant planets with \textit{Gaia} DR4, we ran 102,000 \textit{N}-body simulations of giant planet scattering, split into bins of mass partitioning $\mathcal{Q}$, and compared our results to the demographics of multi-giant systems reported by \cta{lammers2026gaiadr4revealscoplanarity}. Our main conclusions are as follows:

\begin{itemize}
    \item \textbf{The near-coplanarity of giant-planet pairs
    is compatible with a history of planet-planet scattering.} Previous planet--planet scattering simulations \citep[e.g.,][]{chatterjee_2008, simbulan2017connecting} predicted larger mutual inclinations
    than have been inferred from \textit{Gaia} observations \citep{lammers2026gaiadr4revealscoplanarity, handley2026clsgaiaiimutualinclinations, kalinowski2026coplanar}. However, many of the highly inclined pairs
    produced by scattering involve wide-orbiting planets which are not easily discovered. By accounting for selection effects, we can broadly reproduce the observed combination of large eccentricities and small mutual inclinations.

    \item \textbf{The observed orbital architectures disfavor scattering of giants with highly unequal masses.}
    Although the mutual inclination distribution alone cannot constrain the initial mass partitioning,
    the distributions of mass ratios and orbital separations disfavor highly unequal masses. Among the simulations we performed,
    those with $\mathcal{Q}\leq 0.2$ (e.g., mass ratios less extreme than $4{:}2{:}1$) provide
    the best overall match to the observations. This constraint is consistent with the observed mass partitioning of small compact systems $(\mathcal{Q} \approx 0.06)$, but disfavors that of the giant planets in the Solar System $(\mathcal{Q} \approx 0.4)$. Mutual inclination constraints for more distant planet pairs would help constrain $\mathcal{Q}$.

    \item \textbf{Some of the observed systems are difficult to
    explain with scattering alone.}  Our simulations rarely produce very compact eccentric pairs (such as HD~82943), which might be more naturally explained by convergent disk-driven migration.
    Systems with eccentric inner planets significantly more massive than their outer companion, such as HD~202206, were also rare outcomes of our simulations and are especially puzzling.
    
    \item \textbf{Scattering predicts a population of giant planets
    beyond the reach of current RV and astrometric measurements.}
    In our favored ensembles of simulations, about half of systems with one surviving giant planet with an orbital period $P < 30$ years have an additional
    giant planet with $30 < P < 1000$~years.
    Searching for the outer planets with longer-baseline astrometry,
    RV observations, and direct imaging would provide
    further tests of the scattering scenario and the initial mass partitioning.
    
\end{itemize}
The initial and final states of all 102,000 simulations, saved as \texttt{REBOUND} \texttt{Simulationarchive} \citep{rein2017simarchive} files, are available on Zenodo at \href{https://doi.org/10.5281/zenodo.25076685}{doi:10.5281/zenodo.25076685} in the hopes they are useful to the community.

\begin{acknowledgments}

We thank Cristobal Petrovich and Yurou Liu for insightful conversations. This work was improved by discussions with the Planet Formation group at the Center for Computational Astrophysics and with participants at the Rogue Worlds 3 conference.

This project was developed in part at the 2026 \textit{Gaia} Relay in New York City, hosted by the Center for Computational Astrophysics of the Flatiron Institute. This work used computing resources and data services provided by the Flatiron Institute, including the \textit{Gaia} DR4 mirror and computing infrastructure supported by the Scientific Computing Core at the Flatiron Institute, a division of the Simons Foundation.

T.L. is supported by a Flatiron Research Fellowship at the Flatiron Institute, a division of the Simons Foundation.
J.I.E.-R.\ acknowledges support from the Heising-Simons Foundation 51 Pegasi b Fellowship.

\textbf{LLM disclosure: }The generative AI tool Claude Opus 5.5 was used to write code for running, analyzing, and visualizing our simulations; to digitize data from published figures; to identify relevant literature; to suggest sentence-level wording improvements; and to check the manuscript for internal consistency. All text, code, and digitized data were reviewed and verified by the authors, who take full responsibility for the content of the manuscript.
\end{acknowledgments}

\software{\texttt{matplotlib} \citep{hunter_2007}, \texttt{numpy} \citep{oliphantnumpy,vanderwalt2011numpy,harris2020array}, \texttt{pandas} \citep{mckinney2011pandas}, \texttt{REBOUND} \citep{Rein_2012}, \texttt{scipy} \citep{virtanen2020scipy}, \texttt{slurm} \citep{jette2002slurm}}

\bibliography{sample7}{}
\bibliographystyle{aasjournal}


\end{CJK*}
\end{document}